\documentclass[11pt,letterpaper]{article}
\usepackage[letterpaper,hmargin=1.06in,top=1.04in,bottom=1.06in,includefoot,footskip=21pt]{geometry}
\usepackage{amsmath,amssymb,amsthm,booktabs,graphicx,xcolor}
\usepackage[bookmarksnumbered,pdfauthor={Danil Belov, Artem Erkhov, Pavel Osinenko},pdftitle={How Many Queries Can We Save in a Direct Product?},colorlinks=true,linkcolor=link,citecolor=link,urlcolor=link]{hyperref}
\definecolor{link}{HTML}{143C60}
\newcommand{\E}{\mathbb E}
\newcommand{\one}{\mathbf 1}
\newcommand{\cX}{\mathcal X}
\newcommand{\cT}{\mathcal T}
\newcommand{\cY}{\mathcal Y}
\newcommand{\eps}{\varepsilon}
\newcommand{\step}[1]{\par\addvspace{7pt}\noindent\textbf{#1.}\enspace\ignorespaces}
\newtheorem{theorem}{Theorem}
\newtheorem{lemma}[theorem]{Lemma}

\newtheorem{proposition}[theorem]{Proposition}
\newcommand{\risk}{\mathcal R}
\DeclareMathSizes{11.2}{11.2}{8}{6}
\allowdisplaybreaks[2]
\let\originalnormalsize\normalsize
\renewcommand{\normalsize}{\originalnormalsize\fontsize{11.2}{13.5}\selectfont}
\begin{document}
\normalsize
\setlength{\abovedisplayskip}{7pt plus 2pt minus 3pt}
\setlength{\belowdisplayskip}{7pt plus 2pt minus 3pt}
\setlength{\belowdisplayshortskip}{5pt plus 2pt minus 2pt}
\thispagestyle{empty}
\vspace*{0.24in}
\begin{center}
{\LARGE\bfseries How Many Queries Can We Save\\[5pt] in a Direct Product?\par}
\vspace{14pt}
{\large Randomized decision trees under a hard budget\par}
\vspace{20pt}
{\large Danil Belov\textsuperscript{1,2}\qquad
Artem Erkhov\textsuperscript{2}\qquad
Pavel Osinenko\textsuperscript{1,2,3}\par}
\vspace{10pt}
\textsuperscript{1}Central University, Moscow, Russia\\[2pt]
\textsuperscript{2}Center for Engineering Systems and Sciences, Moscow, Russia\\[2pt]
\textsuperscript{3}Sirius University of Science and Technology, Sirius Federal Territory, Russia
\end{center}
\vspace{14pt}
\begin{center}\textbf{Abstract}\end{center}
\noindent
We have $m$ inputs to a Boolean function on $q$ bits. We can read the $qm$ bits in any order. How many can we leave unread while keeping a $90\%$ chance of getting every answer right on every input?

For three bits, OR allows savings of order $\sqrt m$. Changing the test from \emph{at least one} to \emph{exactly one} reduces the savings to order $m^{1/3}$. Parity allows no savings at this success level.

We classify the possible scales for every fixed finite relation in the randomized query model. Mark each input where some exact decision tree can stop early. If the marked set is nonempty and proper, let $L$ be the greatest Hamming distance to it. The savings have order $m^{1/(L+1)}$. Every such power occurs for a total Boolean function. At a deficit of $\lambda m^{1/(L+1)}$ queries, optimal worst-case success tends to
\[
  \exp\bigl(-C_f\lambda^{1+1/L}\bigr).
\]
A finite linear program gives the constant $C_f$. The proof matches a discounted one-copy bound with an algorithm that samples a small fraction of the blocks to decide where to risk an error. The same constant gives the leading term of the negative log success for deficits $d$ with $d/\log m\to\infty$ and $d/m\to0$.

For all budgets, a one-copy game determines log success to within $2\log m+O(1)$ for every Boolean function, even when $q$ grows arbitrarily fast. This holds in the worst case and for independent inputs of known law. For each $m$, one strategy per model works for every budget. It chooses the trees before reading any bits, processes the blocks in order and needs only a stop signal. For each fixed task a second strategy retains an $\Omega(1/m)$ fraction of the optimal worst-case success probability at every budget. This fraction is tight for a Boolean promise function on 14 bits. We also determine three amortized limits left open by Suruga for fixed joint error in $(0,1)$.

\clearpage
\section{Introduction}
A file contains $m$ triples of bits. For each triple, decide whether it contains a one. We win only if every answer is right. The file is fixed before we toss any coins. Reading all $3m$ bits guarantees success. Suppose we can tolerate a $10\%$ chance of losing. How many queries can we save?

Now ask whether a triple contains \emph{exactly} one set bit. For OR, finding a one settles the answer. For exactly-one, we may still need both remaining bits. This changes the power of $m$ in the savings.

A filled circle marks triples on which some exact algorithm can stop early. For OR, flipping one bit of $000$ takes us to a marked triple. For exactly-one, it takes two flips. In each case $000$ is farthest from the marked set. Its distance $L$ determines the power of $m$. The last column gives the limiting probability of getting all $m$ answers right under optimal worst-case play.
\begingroup
\setlength{\unitlength}{1pt}
\newcommand{\plainnode}[2]{%
 \put(#1,0){\circle{15}}%
 \put(#1,0){\makebox(0,0){#2}}}
\newcommand{\markednode}[2]{%
 \put(#1,0){\textcolor{link}{\circle*{15}}}%
 \put(#1,0){\makebox(0,0){\textcolor{white}{\textbf{#2}}}}}
\newcommand{\weights}[3]{%
 \raisebox{-3.6pt}{\begin{picture}(82,15)(0,-7.5)
 \linethickness{.7pt}
 \put(16,0){\line(1,0){7}}\put(38,0){\line(1,0){7}}\put(60,0){\line(1,0){7}}
 \plainnode{8.5}{0}#1{30.5}{1}#2{52.5}{2}#3{74.5}{3}
 \end{picture}}}
\begin{center}
\renewcommand{\arraystretch}{1.6}
\setlength{\tabcolsep}{3pt}
\begin{tabular*}{\linewidth}{@{\extracolsep{\fill}}lcccl@{}}
\toprule
Test on each triple & Number of ones & $L$ & Bits left unread & Limiting success\\
\midrule
At least one bit is set & \weights{\markednode}{\markednode}{\markednode} & 1 & $\lfloor\lambda\sqrt m\rfloor$ & $\exp(-\lambda^2/12)$\\
Exactly one bit is set & \weights{\plainnode}{\markednode}{\markednode} & 2 & $\lfloor\lambda m^{1/3}\rfloor$ & $\exp(-2\lambda^{3/2}/(3\sqrt3))$\\
Odd parity & \weights{\plainnode}{\plainnode}{\plainnode} & \textemdash & $d$ (fixed) & $2^{-\lceil d/3\rceil}$\\
\bottomrule
\end{tabular*}
\end{center}
\endgroup

\noindent
For parity one can concentrate all unread bits in as few triples as possible and guess those answers. Uniform bits show this is optimal. For the other two tests, the right choice of where to leave bits unread depends on the file. The algorithm must learn enough about the file without spending the saving it seeks.

\step{Model}
Let $\varnothing\ne\cX\subseteq\{0,1\}^q$, $q\ge1$. A relation $f$ assigns each $x\in\cX$ a nonempty set $f(x)$ of valid answers in a finite nonempty alphabet $\cY$. A randomized decision tree can query any bit of any block, interleave blocks, and guess. We count individual bit queries. We assume no bit is queried twice, since repeated queries can be simulated for free. The integer cap $t\ge0$ holds on every run, including failed runs. Write $E$ for the event that all $m$ answers are valid and set
\[
 P_*(m,t)=\max_A\min_{\boldsymbol{x}\in\cX^m}\Pr_A(E\mid\boldsymbol{x}),
 \qquad
 P_\mu(m,t)=\max_A\Pr_{\boldsymbol{x}\sim\mu^m,A}(E).
\]
Here $A$ ranges over algorithms obeying the cap. The second model has independent inputs of known law $\mu$. All logarithms are natural. We fix the task as $m$ grows unless stated otherwise.

\subsection{The hierarchy near the full budget}
Mark an input if some deterministic tree correct on the entire domain reads fewer than $q$ bits there. Different marked inputs may use different trees. For a total Boolean function, the marked inputs are exactly those with sensitivity less than $q$. Thus for a nonempty proper marked set, the greatest distance $L$ to the marked set is also the largest radius of a Hamming ball on which the function agrees with parity or its complement. Indeed, center a ball at a vertex at distance $L$ from the marked set. Every vertex strictly inside the ball changes value on every edge. Conversely, parity on a ball forces all its interior vertices to be unmarked.

\newpage
\begin{theorem}[Savings at the full budget]\label{hierarchy}
Let $t_\alpha(m)$ be the least cap with $P_*(m,t)\ge\alpha$, for fixed $0<\alpha<1$. If all inputs are marked, $qm-t_\alpha(m)=\Theta(m)$. If none are marked, $P_*(m,qm-d)\le 2^{-\lceil d/q\rceil}$ for $0\le d\le qm$, so savings are bounded.

Otherwise let $L$ be the greatest Hamming distance from an input to the marked set. Then $1\le L\le q-1$. There is a positive rational $\kappa$ given by~\eqref{lp}. Write
\[
 C_f=\frac{L}{L+1}((L+1)\kappa)^{-1/L}.
\]
For nonnegative integer deficits $d\le qm$ with $d/m^{1/(L+1)}\to\lambda\in[0,\infty]$,
\begin{equation}\label{curve}
 P_*(m,qm-d)\longrightarrow \exp(-C_f\lambda^{1+1/L}).
\end{equation}
In particular,
\[
 qm-t_\alpha(m)=\left(\frac{\log(1/\alpha)}{C_f}\right)^{L/(L+1)}
                  m^{1/(L+1)}+o(m^{1/(L+1)}).
\]
More generally, if $d/\log m\to\infty$ and $d/m\to0$, then
\begin{equation}\label{moderate}
 -\log P_*(m,qm-d)=(C_f+o(1))\,d^{1+1/L}m^{-1/L}.
\end{equation}
\end{theorem}

For every $1\le L<q$, a symmetric Boolean function realizes the corresponding power with $\kappa=\binom q{L+1}$ (Proposition~\ref{truncated}). No other unbounded sublinear power occurs for a fixed relation. The theorem concerns savings from the full $qm$ queries. When all inputs are marked it does not describe the fluctuations about the smaller linear threshold.

\step{Three tests at the same budget}
Leave $\lfloor m^{2/5}\rfloor$ of the $3m$ bits unread. By~\eqref{moderate}, the optimal probability of getting all the ORs right tends to one. For exactly-one it tends to zero as $\exp(-\Theta(m^{1/10}))$. For parity the decay is faster, $\exp(-\Theta(m^{2/5}))$. All three tests have the same leading cost of three queries per block at fixed joint success.

\step{Why distance matters}
Consider exactly-one on triples. The marked inputs have two or three ones. If we could rule them out, a single one would settle the answer. If we could also rule out inputs with one set bit, the answer would be known without reading anything. Each restriction creates new opportunities to stop early. Using one of them on the original domain risks an error on the preceding layer.

For a concrete calculation, take the three strategies for exactly-one in Proposition~\ref{truncated}. Each class there has total weight one. Write $a,b,c$ for their expected gains on their respective layers. The first strategy is exact. The other two have sums of error probabilities at most $a$ and $b$, respectively. Suppose for now that we know the gains, $a<d$ and $d=o(c)$ with $c$ of order $m$.

If $b\ge\sqrt{dc}$, use the middle strategy with probability $d/b$ per block, otherwise using the exact strategy. This saves at least $d$ queries in expectation, with error sum at most $da/b\le d\sqrt{d/c}$. If $b<\sqrt{dc}$, including $b=0$, use the last strategy with probability $d/c$ instead. The error sum is at most $db/c\le d\sqrt{d/c}$ with the same saving guarantee. Both choices are valid probabilities for large $m$.

This upper bound is of order $d^{3/2}/\sqrt m$, which becomes constant at $d\asymp m^{1/3}$. Sections~\ref{layers} and~\ref{strategy} recover the sharp constant, estimate the unknown gains and control the actual savings on each run.

\newpage
\subsection{A bound for every function and every budget}
Award a correct answer on one block a score $z^C$ after $C$ queries, and a wrong answer zero. Let $H_\rho(z)$ be the best score in model $\rho\in\{\mu,*\}$, defined precisely in Section~\ref{converse}. For $g=1/|\cY|$, put
\begin{equation}\label{dual}
 I_\rho(r)=\max_{g\le z\le1}\{r\log z-\log H_\rho(z)\},\qquad r\ge0.
\end{equation}
\begin{theorem}[Hard caps at all rates]\label{exponents}
Let $N=\lceil m\log|\cY|\rceil$. For every task, law $\mu$, integer $m\ge1$ and integer $t\ge0$,
\begin{equation}\label{uniform}
 \frac{g}{e(1+mN)}e^{-mI_\rho(t/m)}
 \le P_\rho(m,t)\le e^{-mI_\rho(t/m)} .
\end{equation}
For a fixed task there is an $a>0$, independent of $\mu,m,t$, such that
\begin{equation}\label{sandwich}
 P_\rho(m,t)\ge a m^{-\beta_\rho}e^{-mI_\rho(t/m)},
 \qquad \beta_\mu=1/2,\quad\beta_*=1.
\end{equation}
For each $m$ the lower bound in~\eqref{uniform} holds for one strategy for all caps in each model. The same is true of~\eqref{sandwich} in the worst case, with a different strategy. They need only a stop signal before the first forbidden query. For known laws the power $1/2$ is necessary in general.
\end{theorem}

\step{The advantage of interleaving}
The strategy in~\eqref{uniform} chooses all trees before reading any bits. It processes blocks in order and adapts only within each block. For Boolean functions, even an algorithm that knows the budget and interleaves queries arbitrarily can improve success by a factor of at most $2e(1+m\lceil m\log 2\rceil)$. Thus
\[
  0\le-\log P_\rho(m,t)-mI_\rho(t/m)\le 2\log m+O(1)
\]
uniformly over Boolean functions of \emph{any} input length. More generally the gap is $o(m)$ if $\log|\cY|=o(m)$. The function $I_\rho$ may itself vary with $m$.

\step{The price of an unknown budget}
For a fixed task,~\eqref{sandwich} gives one strategy an $\Omega(1/m)$ fraction of optimal worst-case success at every budget. Theorem~\ref{loss} shows that this is tight for a Boolean promise function. A cheap estimate and an exact answer require incompatible first queries.

\step{Prior work}
Klauck, \v{S}palek and de Wolf~\cite[Thm.~3]{ksw} prove exponential decay for OR at a small fraction of the full budget. Drucker~\cite{drucker} also treats relations. Ben-David and Blais~\cite[Thm.~1]{bd} characterize the cost of success $\gamma^m$ up to universal constant factors for Boolean functions, for $1/2<\gamma<1$. Their upper bound requires $m\ge c/\min\{2\gamma-1,1-\gamma\}^2$. At $\gamma=\alpha^{1/m}$ the right side grows as $m^2$, so this does not yield~\eqref{curve}.

The discounted score, product rule for functions and tilt of successful leaves come from Ben-David and Blais~\cite[Lemma~5 and Sec.~4]{bd}. See also Agarwal, Ben-David and Blais~\cite[Lemma~5.2]{abb}. The product rule gives the upper bound in~\eqref{uniform}. To prove the lower bound our algorithm switches one block at a time between strategies of nearly equal score and guesses on the switching block. Integrating along a path of optimal strategies gives~\eqref{sandwich} in the worst case. Even that loss would obscure~\eqref{curve}.

Section~\ref{limits} answers a question of Suruga~\cite[Sec.~1.4]{suruga} about three amortized query costs at fixed joint success. The communication model of~\cite{parallel} allows a message to mix blocks.

\newpage\section{A uniform direct product bound}\label{converse}
Let $z=e^{-s}$ for $s\ge0$. On a single input, a correct answer after $C$ queries earns $z^C$ and a wrong answer earns zero. Write $b_T(x)$ for the error indicator of tree $T$ on $x$. For a law $\mu$ and a distribution $\pi$ on trees write
\begin{align*}
 h_x(\pi,z)&=\E_{T\sim\pi}[(1-b_T(x))z^{C_T(x)}],\\
 H_\mu(z)&=\max_\pi \E_{x\sim\mu} h_x(\pi,z),&
 H_*(z)&=\max_\pi\min_x h_x(\pi,z)=\min_\mu H_\mu(z).
\end{align*}
The last equality is finite minimax. A pure tree suffices for $H_\mu$.

\begin{lemma}[Discounted product bound]\label{product}
For an algorithm with total cost $T$ and joint success event $E$ on independent inputs of law $\mu$,
\[
 \E[\one_E z^T]\le H_\mu(z)^m .
\]
Consequently $P_\rho(m,t)\le z^{-t} H_\rho(z)^m$ for $\rho\in\{\mu,*\}$.
\end{lemma}
\begin{proof}
We give the argument for relations, following~\cite[Lemma~5]{bd} and the transcript argument of Drucker~\cite[Sec.~3]{drucker}. Fix the coins. Each transcript $\tau$ restricts each block separately. The conditional laws $\mu_i^\tau$ are still independent. Consider $z^{|\tau|}\prod_i H_{\mu_i^\tau}(z)$. A query changes just one of the $H$ factors. Its old value is at least $z$ times its expected new value, since we could issue that query and then play optimally. Thus the product with the discount cannot increase in conditional expectation. At a leaf it bounds $z^T\Pr(E\mid\tau)$, even for guesses. Average over transcripts and coins. Under a cap, $z^T\ge z^t$. For worst-case success take a minimizing law at $z$ and use its product to bound the minimum over files.
\end{proof}

For $0<z\le g$ a uniform guess scores at least $g$ on every input, and any tree making a query at the root scores at most $g$. Replacing such trees by guesses shows that the optimal values are constant on this interval. At $z=1$ exact trees score one. If $g=1$ success is certain, so assume $0<g<1$.

Optimizing Lemma~\ref{product} over $g\le z\le1$ gives the upper bound in Theorem~\ref{exponents}.
\subsection{One strategy when the block size is unrestricted}\label{mesh}

We prove the uniform bound in Theorem~\ref{exponents}. A problem with using a discounted score is that the cost of a single block may jump across the whole budget. At such a crossing we will guess the answer on that block. The probability of the jump under a suitable change of measure pays for the unused budget.

\step{Weighting the successful runs}
Fix the file in the worst-case model. In the known-law model include the input in the probability space of a block. For a one-block strategy with score $h>0$ at discount $v$, let $B$ be success and draw a cost $Y$ from
\begin{equation}\label{tilt}
 \Pr(Y=j)=Q(j)=v^j\Pr(B,C=j)/h .
\end{equation}
The algorithm never draws from $Q$. We use it to analyze successful runs. Two consequences will matter. For $r\ge0$,
\begin{equation}\label{jump}
  \Pr(Y>r)\le v^r/h .
\end{equation}
Moreover, for independent runs, a vector of costs $(j_i)$ has actual probability of joint success with these costs equal to its probability under the independent tilted laws times $\prod_i h_i v_i^{-j_i}$. Both facts follow directly from~\eqref{tilt}.

\step{Choosing the lists}
Assume $g<1$. Choose $1=z_0>z_1>\cdots>z_N=g$ so that
\[
  H_\rho(z_{a+1})\ge e^{-1/m}H_\rho(z_a)
       \qquad(0\le a<N).
\]
This is possible with $N=\lceil m\log(1/g)\rceil$ by continuity and monotonicity. Space the values of $\log H_\rho$ evenly between $0$ and $\log H_\rho(g)$, or take arbitrary grid points if the function is constant. Choose an optimal mixture at each endpoint, starting with exact evaluation and ending with guesses.

Begin with all $m$ blocks at $z_0$. For each interval, switch blocks one by one in order from its higher endpoint to its lower one. This makes $mN$ switches. For each switch form a candidate strategy that guesses uniformly on the switching block and uses the current endpoint mixtures on all other blocks. Add one candidate that evaluates all blocks exactly using the initial mixture. Pick a candidate uniformly. Draw the trees independently, run them in order and guess any missing answers at the stop signal. The candidate uses neither the file nor the budget in advance.

\step{Why a crossing suffices}
For each block and each endpoint draw an independent cost according to~\eqref{tilt} for that block's mixture. Reuse this draw throughout the time the block is at that endpoint. This couples the totals for all stages of the switch sequence. The last total is zero. Either the initial total is at most $t$, or at least one switch takes the total from above $t$ to at most $t$.

Consider one switch from $z$ to $z'$ in block $i$. Let $S$ be the sum of the other tilted costs. A downward crossing requires $S\le t$ and the old cost on block $i$ to exceed $t-S$. This cost is independent of the other blocks, and its score is at least $H_\rho(z)$. Thus by~\eqref{jump} the probability of this crossing is at most
\begin{equation}\label{cross}
 \E\left[\one_{\{S\le t\}}\frac{z^{t-S}}{H_\rho(z)}\right].
\end{equation}
The other blocks have discounts at most $z$ and scores at least $e^{-1/m}H_\rho(z)$. Therefore the candidate that guesses on block $i$ succeeds with probability at least
\begin{align*}
 g\,e^{-1} H_\rho(z)^{m-1}\E[\one_{\{S\le t\}}z^{-S}]
 &=\frac{g}{e}\,z^{-t}H_\rho(z)^m
       \E\left[\one_{\{S\le t\}}\frac{z^{t-S}}{H_\rho(z)}\right].
\end{align*}
The right side is at least $(g/e)e^{-m I_\rho(t/m)}$ times the crossing probability. The initial candidate succeeds at least as often as its initial tilted cost fits, since $z_0=1$ and it is exact. The sum of the initial event probability and all crossing probabilities is at least one. Averaging over the $1+mN$ candidates proves~\eqref{uniform}. In the worst case the coupling depended on the file, but the distribution on candidates did not.

\section{How errors on one layer pay for savings on the next}\label{layers}

Let $D_0$ be the marked set from Theorem~\ref{hierarchy}. An input belongs to $D_0$ exactly when some bit flip leaves the domain or gives a neighbor with a common valid answer. Indeed, if a tree leaves a bit unread, it must give the same answer after the flip. Conversely, query the other bits first. On the specified pair, give the common answer (or the sole input's answer). Elsewhere, finish by reading the last bit.

If $D_0$ is empty, the domain is closed under every bit flip and hence is the whole cube. Under uniform bits, a leaf with a bit unread in a block has conditional success at most $1/2$ on that block, by pairing completions along the unread bit. At least $\lceil d/q\rceil$ blocks have unread bits. Conditional independence given a transcript, with coins fixed, proves the bound in Theorem~\ref{hierarchy}. If every input is marked, mixing the finitely many witnessing trees gives a positive expected saving on each input. Independent runs and concentration then give linear savings at any fixed success below one.

From now on $D_0$ is nonempty and proper. Write $D_i$ for the inputs at distance $i$ from $D_0$ and $H_i=\bigcup_{j\ge i}D_j$. A shortest cube path to $D_0$ stays in the domain, since leaving it would first visit a marked vertex. Thus every layer up to $L$ occurs. In a proper domain, a path to any missing vertex meets $D_0$ within $q-1$ steps. In the full cube, $D_0$ contains two adjacent vertices, so again $L\le q-1$.

\begin{lemma}\label{peel}
For $0\le i\le L$, the points of $H_i$ where some tree exact on $H_i$ can save a query are precisely $D_i$.
\end{lemma}
\begin{proof}
For $i\ge1$, each point in $D_i$ has a neighbor in $D_{i-1}$, so the pair construction above works on $H_i$. Each point in $H_{i+1}$ has all its neighbors in $H_i$ and shares no valid answer with any of them. Every bit is necessary there. The case $i=0$ is the definition.
\end{proof}

\subsection{The one-copy program}\label{program}
For a deterministic tree $T$ write $b_T(x)$ for its error indicator and $G_T(x)=q-C_T(x)$ for its saving. Partition the trees into $\cT_0$, the exact trees, and $\cT_j$ for $1\le j\le L+1$, the trees whose highest layer with an error is $D_{j-1}$. Thus a tree in $\cT_j$ is exact on $H_j$ and saves nothing on $H_{j+1}$. For this convention set $H_i=\varnothing$ when $i>L$.

Assign nonnegative weights $w_T$ to trees of classes $0,\ldots,L$. Only class zero has to be a probability distribution. On $x\in D_i$ define
\[
  g_i(x)=\sum_{T\in\cT_i}w_T G_T(x),\qquad
  e_{i+1}(x)=\sum_{T\in\cT_{i+1}}w_T b_T(x)\quad(i<L).
\]
Here $g_L$ is defined by the first formula as well. Let $\kappa$ be the maximum of $k$ subject to
\begin{equation}\label{lp}
 \sum_{T\in\cT_0} w_T=1,\quad
 e_{i+1}(x)\le g_i(x)\ (x\in D_i,\ i<L),\quad
 g_L(x)\ge k\ (x\in D_L).
\end{equation}
A tree in class $i+1$ makes at least one error on $D_i$. Writing $W_j=\sum_{T\in\cT_j}w_T$ for $0\le j\le L$, we see that $W_{i+1}$ for $i<L$ is at most $\sum_{x\in D_i}g_i(x)\le q|D_i|W_i$. The feasible weights form a compact rational polytope. The maximum exists and is rational by linear programming.

There is a feasible choice with every $g_i(x)>0$. First mix exact witnesses for the marked points. At each subsequent layer use one tree per point that skips the last query on the pair leading back to the preceding layer. Assign sufficiently small positive weights to preserve all inequalities. This proves $\kappa>0$. By convex combination with an optimum, we can keep all gains positive and make $\min_{D_L}g_L$ arbitrarily close to $\kappa$.

\subsection{The first nonzero term in the discounted gain}
At $z=e^{-s}$ the score for reading every bit is $e^{-qs}$. The first improvement on this score comes at a power of $s$ determined by the number of layers.

\begin{lemma}\label{expansion}
As $s\downarrow0$,
\[
 \log H_*(e^{-s})= -qs+(\kappa+o(1))s^{L+1}.
\]
\end{lemma}
\begin{proof}
Multiply every score by $e^{qs}$. The normalized score of querying everything is one. Let $\pi_s$ be optimal and let $p_i$ denote its mass on $\cT_i$. On input $x$ the excess over one is
\begin{equation}\label{excess}
 \sum_T \pi_s(T)(1-b_T(x))(e^{sG_T(x)}-1)
   -\sum_T\pi_s(T)b_T(x)\ \ge 0.
\end{equation}
On $D_i$ only classes $j\ge i$ can contribute to the first sum. Summing over $D_i$ gives
\[
 p_{i+1}\le |D_i|(e^{qs}-1)\sum_{j\ge i}p_j .
\]
Sum these bounds for $i$ from $a$ to $L$. This gives
$\sum_{j\ge a+1}p_j\le O(s)\sum_{j\ge a}p_j$ and hence $p_i=O(s^i)$.

On any sequence $s\downarrow0$, pass to a subsequence on which $\pi_s(T)/s^i$ converges to $w_T$ for every $T\in\cT_i$, including $i=L+1$. Class zero has limiting mass one. On $D_i$, divide~\eqref{excess} by $s^{i+1}$. The gain tends to $g_i(x)$, since $e^{sG}-1=sG+O(s^2)$ uniformly and higher classes have too little mass. The loss tends to $e_{i+1}(x)$ for $i<L$. These are exactly the constraints in~\eqref{lp}. On $D_L$ drop the nonnegative loss. The normalized minimum excess divided by $s^{L+1}$ has limsup at most $\min_{D_L}g_L\le\kappa$ on this subsequence. The subsequence argument and $\log(1+u)\le u$ give the upper bound.

For the other direction choose feasible weights with positive gains. Fix $0<\delta<1$ and give each class-$i$ tree mass $((1-\delta)s)^i w_T$ for $0\le i\le L$. The total mass is $1+O(s)$, so normalize by this sum. On $D_i$ for $i<L$ the coefficient of $s^{i+1}$ in~\eqref{excess} is at least $(1-\delta)^i\delta g_i(x)>0$. On $D_L$ the coefficient of $s^{L+1}$ is $(1-\delta)^L g_L(x)$. By finiteness the latter layer sets the minimum for small $s$. Now let $\min_{D_L}g_L$ approach $\kappa$ and let $\delta$ decrease to zero.
\end{proof}

For $0<d=o(m)$ choose $s=(d/((L+1)\kappa m))^{1/L}$. Lemmas~\ref{product} and~\ref{expansion} give
\begin{equation}\label{risk}
 -\log P_*(m,qm-d)\ \ge\ (1-o(1))\risk_\kappa(d,m),\qquad
 \risk_k(d,m)=\frac{L}{L+1}\,d\left(\frac{d}{(L+1)k m}\right)^{1/L}.
\end{equation}
To get the constant in the limit we must achieve this bound even when $\risk_\kappa$ is of order one.

\section{Learning where to save queries}\label{strategy}
We prove the reverse inequality in~\eqref{risk} when $d/\log m\to\infty$ and $d/m\to0$. Fix feasible weights with positive gains and let $k=\min_{D_L}g_L>0$. We first explain the choice of strategy as if we knew the file's layer totals. We then estimate just these totals.

\subsection{Choosing one class of trees}
Write $N_i$ for the number of blocks in $D_i$ and put
\[
 A_i=\sum_{\ell:\,x_\ell\in D_i}g_i(x_\ell).
\]
Using class zero everywhere saves $A_0$ queries in expectation, without error. For a chosen $j\ge1$, use each $T\in\cT_j$ with probability $p w_T$ on each block, and use the exact mixture with the remaining probability $1-pW_j$. Make choices independently. On layer $j$ this contributes $pA_j$ expected savings. A cost of this change is that we retain only $(1-pW_j)A_0$ expected savings on layer zero from the exact mixture. Here $W_j$ is the total class weight. We will have $p=o(1)$.

Where can this change cause errors? On $D_{j-1}$ the sum of error probabilities is at most $pA_{j-1}$ by~\eqref{lp}. On earlier layers it is at most $p W_j\sum_{i<j-1}N_i$. We need to control both terms, including when a layer is almost empty.

Fix $0<\eps<1/20$. Take $K\ge1$ so large that $K g_i(x)\ge\max\{k,W_1,\ldots,W_L\}$ for every $i,x\in D_i$. For nonnegative totals $a=(a_0,\dots,a_L)$ put
\[
 B_i(a)=a_i+K\sum_{\ell<i}a_\ell+\eps d.
\]
Thus $p B_{j-1}(A)$ bounds the sum of error probabilities and $B_L(A)\ge km$.

\begin{lemma}\label{ratio}
If $B_L(a)> K^L B_0(a)$, some $j\in\{1,\ldots,L\}$ with $a_j>0$ satisfies
\[
 \frac{B_{j-1}(a)}{a_j}
 \le \frac{1}{(B_L(a)/B_0(a))^{1/L}-K}.
\]
\end{lemma}
\begin{proof}
Put $R=\max_{1\le j\le L}a_j/B_{j-1}(a)$. Then
$B_j(a)\le a_j+K B_{j-1}(a)\le(R+K)B_{j-1}(a)$.
Multiplying over the layers proves the claim.
\end{proof}

Ignoring small margins for a moment, we seek $pA_j=d-A_0$ when $A_0<d$. The lemma bounds the resulting error sum to leading order by $(d-A_0)(A_0/(km))^{1/L}$. Its maximum over $A_0$ is precisely $\risk_k(d,m)$. This calculation explains why a single class suffices. The small extra term $\eps d$ in $B_i$ lets us implement the choice from samples.

\subsection{Sampling and enforcing the cap}\label{pilot}
Independently include each block in a sample with probability $\eps$. Read sampled blocks in full. Let $\widehat A_i$ be the sum of $g_i$ on sampled layer-$i$ blocks divided by $\eps$. The true total on unsampled blocks is $A_i'=A_i-\eps\widehat A_i$. It is used only in the analysis.

For this argument consider the plan without a cap. With probability at least $1-O_\eps(e^{-c_\eps d})$, simultaneously for all $i$,
\begin{equation}\label{accurate}
  |\widehat A_i-A_i|\le \eps^2(A_i+\eps d).
\end{equation}
Here and below $c_\eps>0$ may decrease and all bounds are uniform over files for the fixed weights. Indeed, each estimate is a sum of independent variables bounded by $M/\eps$, where $M=\max_{i,x\in D_i}g_i(x)$. Its variance is at most $M A_i/\eps$. Bernstein's inequality at the displayed deviation gives the claim, including $A_i=0$.

Condition on a sample satisfying~\eqref{accurate} and abbreviate $a=\widehat A$. Solving the inequalities for $A_i$ gives
\begin{align}
 A_i'&\ge (1-2\eps)a_i-2\eps^3d,\qquad
 A_i\le (1+2\eps^2)a_i+2\eps^3d, \label{estimate}\\
 B_i(A')&\le (1+O(\eps^2)) B_i(a),\qquad
 B_L(a)\ge (1-O(\eps^2))km .\label{estB}
\end{align}
The constants in $O(\cdot)$ may depend on the weights and the task, but are independent of $\eps$. The additive errors in the first line are absorbed by the floor $\eps d$ in the second.

If $a_0\ge (1+8\eps)d$, use the exact mixture on all unsampled blocks. By~\eqref{estimate} its expected saving exceeds $(1+\eps)d$. Otherwise choose $j$ maximizing $a_j/B_{j-1}(a)$ and put
\begin{equation}\label{p}
   p=\frac{(1+8\eps)d-a_0}{a_j}.
\end{equation}
Use the mixture of classes $0$ and $j$ on the unsampled blocks. If a sample gives a zero denominator or $pW_j>1$, use the exact mixture instead. These exceptions never occur on the good event for sufficiently large $m$. In fact $B_0(a)=O(d)$, so Lemma~\ref{ratio} and~\eqref{estB} imply
\[
 \frac{B_{j-1}(a)}{a_j}\le
 (1+O(\eps^2)+o(1))\left(\frac{a_0+\eps d}{km}\right)^{1/L}.
\]
Since $B_{j-1}(a)\ge\eps d$, we have $p=O_\eps((d/m)^{1/L})=o(1)$.

For the analysis, plan all queries without truncation. The expected saving in the second case is at least
\[
 (1-pW_j) A_0'+p A_j'
 \ \ge\ (1-2\eps)(1+8\eps)d-2\eps^3(1+p)d-o(d)
 \ \ge\ (1+\eps)d .
\]
In either case, the savings are independent across unsampled blocks and lie in $[0,q]$. A multiplicative Chernoff bound after division by $q$ gives probability at most $e^{-c_\eps d}$ of saving fewer than $d$ queries.

Let $u_\ell$ be the conditional probability of an error on block $\ell$ in this untruncated plan. In the exact case the sum is zero. Otherwise it satisfies
\begin{align*}
 \sum_\ell u_\ell
 &\le p B_{j-1}(A')\\
 &\le (1+O(\eps^2)+o(1))\bigl((1+8\eps)d-a_0\bigr)
          \left(\frac{a_0+\eps d}{km}\right)^{1/L}\\
 &\le (1+O(\eps^2)+o(1))\risk_k((1+9\eps)d,m).
\end{align*}
For the last step maximize $(D-y)(y/(km))^{1/L}$ on $[0,D]$ at $y=D/(L+1)$, with $y=a_0+\eps d$ and $D=(1+9\eps)d$.

The error events are independent given the sample and $\max_\ell u_\ell=o(1)$. Their joint avoidance probability is therefore at least $\exp(-(1+o(1))\sum_\ell u_\ell)$. We need no independence between errors and savings. Stop before exceeding $qm-d$ queries, even during sampling, and guess any missing answers. Whenever the plan saves at least $d$ queries, truncation does nothing. Subtracting the two exceptional probabilities gives
\[
 P_*(m,qm-d)\ \ge\
 \exp\bigl(-(1+O(\eps)+o(1))\risk_k(d,m)\bigr)-O_\eps(e^{-c_\eps d}).
\]
The subtraction changes the negative logarithm by $o(\risk_k)$ since $\risk_k=o(d)$ and $|\log\risk_k|=O(\log m)=o(d)$. First let $m$ grow at fixed weights and $\eps$, then send $\eps$ to zero and $k$ to $\kappa$. This proves the matching bound.

For $d/m^{1/(L+1)}\to\lambda>0$ finite, substitution gives the claimed limit. For $\lambda=0$ compare with each fixed positive multiple of $m^{1/(L+1)}$ and let the multiplier decrease to zero. For a diverging ratio use the reverse comparison. The limiting curve is continuous and strictly decreasing, so bracketing any fixed target success between two nearby points on it proves the assertion about the largest deficit. This completes the proof of Theorem~\ref{hierarchy}.

\newpage\section{Computing the constant}\label{examples}

\subsection{Every power occurs}
For $1\le L<q$, let
\[
 f_{q,L}(x)=\min\{|x|,L\}\bmod 2,
\]
where $|x|$ is Hamming weight. These functions alternate up to weight $L$ and then stay constant. The marked inputs have weight at least $L$. Layer $i\ge1$ has weight $L-i$.

\begin{proposition}\label{truncated}
For $f_{q,L}$ the optimum in~\eqref{lp} is $\kappa=\binom q{L+1}$.
\end{proposition}

\begin{figure}[h]
\centering
\includegraphics[width=\linewidth]{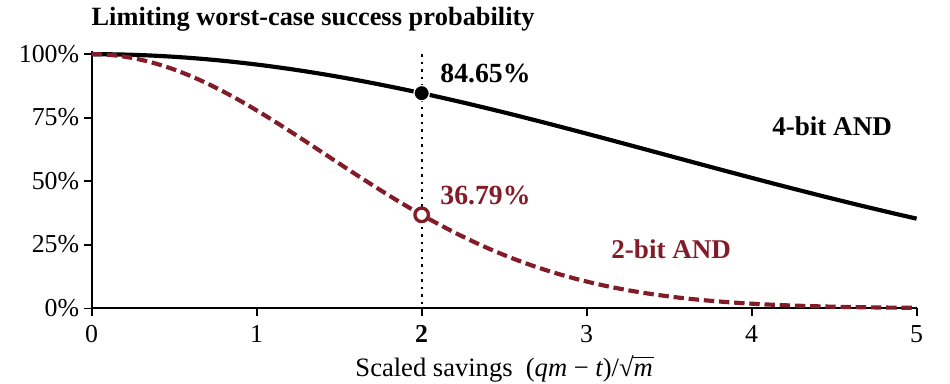}
\caption{AND on $m$ blocks of $q$ bits. If we leave $\lfloor 2\sqrt m\rfloor$ bits unread, the optimal worst-case probability of getting all $m$ answers right tends to $e^{-1}\approx36.79\%$ for pairs and $e^{-1/6}\approx84.65\%$ for blocks of four.}
\label{fig:window}
\end{figure}

For $L=1$ the function is OR. Theorem~\ref{hierarchy} gives
\[
 P_*(m,qm-\lfloor\lambda\sqrt m\rfloor)\longrightarrow
 \exp\left(-\frac{\lambda^2}{2q(q-1)}\right).
\]
Complementing the inputs and the answers gives the same law for AND. Figure~\ref{fig:window} compares two block sizes at the same saving. For example, if a block contains a single zero, a random query order leaves $(q-1)/2$ bits unread on average once we find it.

For $q=3$ and $L=2$ we recover exactly-one. At any fixed success probability $\alpha\in(0,1)$ the savings grow more slowly,
\[
 3m-t_\alpha(m)=
 \left(\frac{3\sqrt 3}{2}\log(1/\alpha)\right)^{2/3}m^{1/3}+o(m^{1/3}).
\]

Take the triples in the introduction and fix the success probability at $90\%$. When the number of triples grows from $m$ to $64m$, the ratio of the new savings to the old tends to eight for OR and four for exactly-one. For parity we must still read every bit.

\newpage
\begin{proof}[Proof of Proposition~\ref{truncated}]
First bound the total saving of exact trees over inputs of weight $L$. Each such input must reveal all $L$ ones. Otherwise flipping an unread one changes the answer. Under a uniform input of weight $L$, any adaptive ordering of the queries sees a uniform set of $L$ one-positions. Indeed, the unread positions are exchangeable at every step. Complete the order arbitrarily after stopping. The expected number of zeros after the last one is $(q-L)/(L+1)$ by symmetry of the $L+1$ gaps. A random order stopping at the $L$th one or at exhaustion attains this mean on each such input. Hence the maximum total is
\[
 \binom qL\frac{q-L}{L+1}=\binom q{L+1}.
\]

Next take $j\ge1$ and put $w=L-j$. A tree in $\cT_j$ is exact on all weights at most $w$. At a weight-$w$ input it must read all $w$ ones. Each unread zero gives a distinct weight-$(w+1)$ neighbor on which the tree errs. No two weight-$w$ inputs can charge the same error. They would reach the same leaf as the erroneous input, yet the $w$ observed ones identify the weight-$w$ input. Thus total gain at weight $w$ is at most total loss at weight $w+1$. Apply~\eqref{lp} successively down to weight zero, whose only input is the top layer.

To attain the bound, start with the random order above. At each step split the gain of each weight-$(w+1)$ input $y$ equally among its $w+1$ downward edges. For an edge to $x$ use this share as the weight of the tree that reads all other bits first, gives $f_{q,L}(x)$ on the pair, and finishes exactly elsewhere. This tree errs only on $y$ and saves one query on $x$. Every unit of gain passes to the next layer without loss.
\end{proof}

\subsection{A linear program of polynomial size in the truth table}\label{flow}
The tree list in~\eqref{lp} can be avoided. For each class $j=0,\ldots,L$ use the $3^q$ partial assignments $\sigma\in\{0,1,?\}^q$. At each assignment, split incoming mass among stopping with answer $y$ and querying any unset coordinate. Permit a stop only if $y$ is valid throughout the subcube's intersection with $H_j$. A query sends its entire assigned mass to \emph{each} of its two children. Sum incoming contributions from all parents. Root mass is one for class zero and a free nonnegative variable for every other class.

For a fixed $x$, sum the stopping masses at assignments consistent with $x$. Weight them by the number of unset bits to compute gain on $D_j$, or by answer invalidity to compute loss on $D_{j-1}$ for $j>0$. These are linear forms. To see why they represent tree weights, normalize the root mass if positive and choose actions at each reached assignment in proportion to the split. For every $x$ consistent with that assignment, the probability of reaching it equals its incoming mass divided by root mass. This follows by induction since for fixed $x$ the incoming paths are disjoint. Preselecting all actions gives a distribution on trees. Conversely, tree weights give feasible flows by adding their contributions along paths.

The flow permits trees exact on $H_j$ that are also exact on $H_{j-1}$ when $j>0$. Such trees have zero loss on $D_{j-1}$ and zero gain on $D_j$ by Lemma~\ref{peel}. Discarding them changes neither quantity. Thus the program is equivalent to~\eqref{lp}. It has $O((L+1)(q+|\cY|)3^q)$ variables and polynomial encoding length in an explicit full truth table. This size bound is in the ambient cube, which can be much larger than a sparse promise domain.

\section{Sharper factors for fixed tasks}\label{rates}
We prove~\eqref{sandwich} and the sharpness assertion of Theorem~\ref{exponents}. We may assume $g<1$.
Two consequences of~\eqref{dual} are useful. First, $I_\rho$ is Lipschitz with constant $\log(1/g)$. Thus~\eqref{uniform} and~\eqref{sandwich} give $-\log P_\rho(m,\lfloor mr\rfloor)=m I_\rho(r)+O(\log m)$ as $m$ grows. Second, interchanging two maxima yields $I_*(r)=\max_\mu I_\mu(r)$. The maximizing law may depend on $r$.
\subsection{Independent inputs of known law}
Let $B$ denote success on one block. Dividing the score by $z^t$ gives each successful run of cost $j\le t$ weight $z^{j-t}$. This can greatly exceed one if $j$ is small. To reverse the bound we look for successful runs whose cost is close to $t$.

For a one-block strategy with score $h>0$, use the tilted law $Q$ from~\eqref{tilt} at discount $z$. Each successful leaf gets weight proportional to its score~\cite[Sec.~4]{bd}. Run $m$ independent copies without a cap. Write $E_0$ for joint success and $T_0$ for total cost. For a sum $S$ of $m$ independent draws from $Q$,
\begin{equation}
 \Pr(E_0,T_0=j)=h^m z^{-j}\Pr(S=j).
 \label{identity}
\end{equation}
Stopping at $t$ and guessing preserves success when $T_0\le t$. Since $S$ may skip $t$, we look for mass in a short interval.

Let $c_\mu$ be the least mean cost of an exact tree on the support of $\mu$. Fix a large constant $D$ depending only on $q$. If $t\le D$, repeating an optimal guess at $g$ gives at least $g^D e^{-mI_\mu(t/m)}$. Otherwise put $v=\min\{c_\mu,(t-D)/m\}$. The interval $[mv-D,mv+D]$ now ends at or below $t$. Choose $z$ maximizing~\eqref{dual} at $v$, taking $z=1$ if $v=c_\mu$.

We can attain $H_\mu(z)$ with mean cost $v$ under $Q$. For each positive tree score, the first two derivatives of its log in $\log z$ are the mean and variance under $Q$. Thus $\log H_\mu$, the maximum of these convex functions, is convex. Its one-sided slopes are the extreme means of the optimal trees. At an interior optimum these bracket $v$. At $g$ a guess has slope zero, and at $1$ the smallest maximizing slope is $c_\mu$, so the same holds at either endpoint. Mixing at most two such trees suffices since equal scores preserve the weights in~\eqref{tilt}. Ben-David and Blais~\cite[Prop.~28]{bd} choose the weights to prescribe the probability of success. Here we prescribe the mean cost under $Q$ to place $S$ near the cap.

Write $\sigma^2=\mathrm{Var}(S)$. If $\sigma\le D/2$, Chebyshev gives $\Pr(|S-mv|\le D)\ge3/4$. Otherwise Berry--Esseen~\cite{berry} gives error at most $C_0 q/\sigma$ per endpoint since the third absolute centered moment of a summand is at most $q$ times its variance. We may take $C_0=1$. The normal mass is at least $2\phi(2)D/\sigma$ for the standard normal density $\phi$. Choose $D$ so $2\phi(2)D>2C_0q$. As $\sigma\le q\sqrt m$, the interval has mass at least a constant times $1/\sqrt m$. If $mv=t-D$, then $z^{t-S}\ge g^{2D}$ there. Otherwise $z=1$. By~\eqref{identity} we therefore retain at least a constant times $H_\mu(z)^m z^{-t}/\sqrt m$. Since $H_\mu(z)^m z^{-t}\ge e^{-mI_\mu(t/m)}$, this proves the lower bound.
\subsection{One strategy for every input and budget}\label{path}
Could we use the preceding argument with a law that maximizes $I_\mu(r)$? Its strategy controls an average and may fail on some files. Even the mean cost under~\eqref{tilt} depends on the file.

We choose a point at random on a path from exact evaluation to guessing. For each file we need enough probability near the cap, wherever on the path this occurs.

\begin{lemma}\label{optimalpath}
There is a continuous piecewise $C^1$ path
$u\mapsto (z(u),\pi(u))$, $0\le u\le1$, with bounded one-sided derivatives. It starts at $z=1$ with an exact strategy and ends at $z=g$ with a strategy using only guesses. At each point $\pi(u)$ attains $H_*(z(u))$.
\end{lemma}
\begin{proof}
At fixed $z$, maximize $w$ over mixtures $\pi$ of trees subject to $0\le w\le h_x(\pi,z)$ for all $x$. This compact polytope has an optimal vertex. A basis of tight constraints determines it even in case of degeneracy.

There are finitely many trees, hence finitely many bases. By Cramer's rule each nonsingular basis gives rational functions of $z$. Split $[g,1]$ at the zeros of their denominators and of the nonzero numerators in the feasibility tests and pairwise value comparisons. One basis stays optimal on each open interval. Its coordinates are bounded, so any endpoint singularities are removable. Their derivatives are then bounded. By continuity of $H_*$ the limiting mixtures are optimal.

At each switch both limits are optimal for the same $z$. Join them by a line segment in the convex set of optima. Likewise join the endpoints to an exact tree at $1$ and an optimal mixture of guesses at $g$. Parametrize each piece linearly in $z$ or along its segment.
\end{proof}

Before reading any bits, choose $u=0$, $u=1$ or $u$ uniform on $[0,1]$, each with probability $1/3$. Given this common $u$, draw $m$ independent trees from $\pi(u)$ and run them in order. At the stop signal guess all missing answers. We use this same rule for every file and cap.

Fix a file $(x_1,\ldots,x_m)$ and write $z=z(u)$. For input $x_i$ the score is $h_i=h_{x_i}(\pi(u),z)\ge H_*(z)\ge g$. Denote its law in~\eqref{tilt} by $Q_{i,u}$. On each smooth piece the numerator and denominator in~\eqref{tilt} have bounded derivatives by Lemma~\ref{optimalpath}. The denominator is at least $g$. Since there are finitely many pieces and inputs, one constant $M_0\ge1$ bounds $\sum_{j=0}^q|Q'_{i,u}(j)|$ for all of them. Draw independent $Y_i\sim Q_{i,u}$ and set $S=\sum_i Y_i$.

Let $p(u)$ be the success probability given $u$ and cap $t$. Put $V=\exp[-mI_*(t/m)]$. Multiplying~\eqref{tilt} across copies as in~\eqref{identity} and using $z^{-t}\prod_i h_i\ge V$ gives
\begin{equation}
 p(u)\ge V\sum_{j\le t}z^{t-j}\Pr_u(S=j).
 \label{window}
\end{equation}
If $t<q$, guessing gives $p(1)\ge Vg^q$. Otherwise consider $F(u)=\Pr_u(S\le t-q)$. We leave room for one copy to use all $q$ queries. Since guesses cost nothing, $F(1)=1$. At $u=0$ we have $z=1$, so $p(0)\ge VF(0)$.

If $F(0)$ is small, $F$ must change along the path. Write $S_{-i}=S-Y_i$. Differentiating the finite product of laws gives
\[
 F'(u)=\sum_{i=1}^m\E_u\!\left[
   \sum_{j=0}^q Q'_{i,u}(j)\one_{\{S_{-i}+j\le t-q\}}
 \right].
\]
For a fixed subtotal $S_{-i}$ the inner sum vanishes if the indicator is constant in $j$, since $\sum_j Q'_{i,u}(j)=0$. Thus only subtotals satisfying
\[
 S_{-i}\le t-q<S_{-i}+q
\]
can contribute. We then have $t-2q<S_{-i}\le t-q$ for each such subtotal. Whatever value $Y_i$ takes, $t-2q<S\le t$. Hence by~\eqref{window},
\begin{align*}
 |F'(u)|&\le mM_0\Pr_u(t-2q<S\le t)\\
 &\le mM_0 g^{-2q}p(u)/V .
\end{align*}
The integral of $|F'|$ is at least $1-F(0)$, so
\[
 V\le p(0)+mM_0 g^{-2q}\int_0^1 p(u)\,du .
\]
Our mixture therefore succeeds with probability at least $V/[3(1+mM_0 g^{-2q})]$ on every file. For $t<q$ the choice $u=1$ alone gives this much. This proves the remaining lower bound in Theorem~\ref{exponents}.

\subsection{Sharpness for known laws}
Consider AND on independent fair pairs with $19\mid m$ and $t=28m/19$. The best scores with zero and exactly one query are $3/4$ and $3z/4$. Reading again only after a one earns $(z+z^2)/2$. This is optimal near $z=9/10$. At that point its mean cost under~\eqref{tilt} is $1+z/(1+z)=t/m$, so $z$ maximizes~\eqref{dual}.

For each pair draw two independent fair bits $X_i,Y_i$. Return $X_i$ for whichever position the algorithm reads first and $Y_i$ for the other. Each new query still reveals an independent fair bit, even for an adaptive algorithm. Exact evaluation in this order would cost
\[
 T_{\rm ex}=m+\sum_{i=1}^m X_i\sim m+\mathrm{Bin}(m,1/2).
\]
This counts $X_i$ even for untouched pairs.

Fix the coins and the transcript at stopping. Let $U$ count untouched pairs and $R$ pairs where the only bit read was one. Unread bits remain independent and fair. Each untouched AND is zero with probability $3/4$. Each of the $R$ other answers is a fair bit. Hence conditional success is at most $(3/4)^U 2^{-R}$.

For every completion of this transcript, $T_{\rm ex}\le t+2U+R$. With $w=\sqrt{3/4}$ the conditional bound is at most $w^{2U+R}\le w^{(T_{\rm ex}-t)_+}$. Average first over completions, then over transcripts and coins. Thus
\[
 P_\mu(m,t)\le \E\, w^{(T_{\rm ex}-t)_+},\qquad y_+=\max(y,0).
\]
The cost of the exact tree has the same law as $T_{\rm ex}$. By~\eqref{identity}, with $S\sim m+\mathrm{Bin}(m,9/19)$,
\[
 \frac{P_\mu(m,t)}{e^{-m I_\mu(t/m)}}
 \le \E\!\left[z^{t-S}w^{(S-t)_+}\right].
\]
Since $w<z<1$, the weights sum to at most $1+z/(1-z)+w/(z-w)$. By Stirling's formula each mass is $O(m^{-1/2})$. Thus the factor $m^{-1/2}$ in~\eqref{sandwich} is necessary in general for $P_\mu$. The sharp factor for $P_*$ when $t$ is given in advance remains open.

\section{The cost of learning the budget only at the end}\label{stop}
Allow a different algorithm for each $m$. It receives no information about $t$ until it attempts query $t+1$, at which point it must answer. It can stop earlier. Write $p_A(m,t)$ for its minimum success probability over files when stopped under this rule. By Theorem~\ref{exponents}, every fixed task admits a single strategy with
\[
  \min_{0\le t\le qm}\frac{p_A(m,t)}{P_*(m,t)}\ge a/m .
\]
We show that this ratio is best possible in order, even with one correct bit per input.

\begin{theorem}\label{loss}
There is a fixed Boolean promise function on $14$ bits and an absolute constant $C$ such that for every $m\ge1$ and every stop-signal strategy $A$,
\[
 \min_{0\le k\le m}
 \frac{p_A(m,m+2k)}{P_*(m,m+2k)}\le \frac{C}{m+1}.
\]
\end{theorem}
\begin{proof}
A block consists of three data bits and eleven auxiliary bits. Its answer is the parity of the data bits. Exactly seven of the eleven auxiliary bits agree with the answer. We can read the three data bits for certainty, or one random auxiliary bit for success $p=7/11$ on every input. These two choices require different first queries.

\step{Two optimal ways to spend queries}
Take the data bits uniform and, conditional on parity, choose the seven agreeing positions uniformly. Put $z=\sqrt p$ and $H=z^3=pz$. For any partial transcript with $j$ distinct bits read, let $u$ be the best conditional probability of a correct answer. We claim
\begin{equation}\label{two}
 z^j u\le H,
\end{equation}
with equality precisely after reading one auxiliary bit alone or all three data bits alone.

Any proper subset of the data bits is independent of the pair consisting of the parity and the auxiliary string. With no observations $u=1/2<z^3$. For $j=1$ the best success is $p$ on an auxiliary bit and $1/2$ on a data bit. For $j=2$ the largest posterior occurs for two agreeing auxiliary bits. It equals
\[
 \frac{\binom72}{\binom72+\binom42}=\frac79<z.
\]
Disagreement leaves a fair parity. With at most one auxiliary observation and two queries in total, $u\le p$. For $j=3$ any transcript missing a data bit is consistent with both answers since each type of auxiliary bit occurs at least four times. For $j>3$ the discount alone gives strict inequality. This proves~\eqref{two}. The argument holds for adaptive transcripts since, after fixing the coins, a path specifies only the observed bits.

On $m$ independent blocks of this law the terminal posterior factors. With $t_k=m+2k$,~\eqref{two} bounds average success by $H^m z^{-t_k}$. If $k$ is known, read the three data bits on $k$ blocks and a uniformly chosen auxiliary bit on each remaining block, independently. Thus
\begin{equation}\label{exactopt}
 P_*(m,t_k)=H^m z^{-t_k}=p^{m-k}=e^{-mI_*(t_k/m)} .
\end{equation}
The last equality follows from~\eqref{uniform} and $H_*(z)=H$, which follows by reading the data bits and applying~\eqref{two} on the single-block law.

\step{A single path for all budgets}
Fix the coins of $A$ and follow the path without a stop signal up to $3m$ queries. Pad any early halt with fresh queries whose answers are ignored. A repeated query can also consume a fresh query in its place, caching the extra bit and supplying the requested answer from memory. This preserves the number of steps and simulates every stopped run. There are $14m$ bits available. The output at any cap $t_k$ is a function of its length-$t_k$ prefix.

On each extended path assign a target cost to every block. Assign one if the first bit read there is auxiliary, three if it is a data bit, and one if untouched on the extended path. Let $T$ be the sum of these target costs. At any prefix where a block attains equality in~\eqref{two}, the number of queries to it already equals its target cost. On every other block the discrepancy is at most $13$. Thus at least $|t_k-T|/13$ blocks have strict inequality at time $t_k$.

Since there are finitely many one-block observations, let $\eta<1$ be the largest strict ratio $z^j u/H$. Conditional on a prefix, the chance of success divided by $H^m z^{-t_k}$ is at most the product of the $m$ ratios. This product is at most $\eta^{|t_k-T|/13}$ on \emph{every} continuation. We have conditioned only on the prefix, so no independence given $T$ is needed. Average over the full path and coins and sum over $k$. Minimum success is bounded by average success, so~\eqref{exactopt} gives
\[
 \sum_{k=0}^m\frac{p_A(m,t_k)}{P_*(m,t_k)}
  \le \E\sum_{k=0}^m \eta^{|t_k-T|/13}
  \le \sum_{r\in\mathbb Z}\eta^{|r|/13}=:C .
\]
At least one ratio is at most $C/(m+1)$.
\end{proof}
The loss here comes from having to choose queries before knowing the budget. The known-cap optimum attains the discounted bound exactly at every $t_k$.

\section{The cost of a fixed success probability}\label{limits}
Fix joint success $\alpha=1-\varepsilon\in(0,1)$. For mean cost remove the cap and count failed runs too. Under $\mu^m$ minimize $\E T$ with $\Pr(E)\ge\alpha$. For $*$ minimize $\max_x\E_A[T\mid x]$ with $\min_x\Pr_A(E\mid x)\ge\alpha$.

On one copy, let $c_\mu$ be the least mean cost of an exact tree on $\operatorname{supp}\mu$. Let $c_*$ be the least worst-case mean cost of a randomized algorithm exact on $\cX$. For AND on fair pairs $c_\mu=3/2$ and $c_*=2$ since $11$ forces both queries.

\begin{theorem}\label{cost}
Fix the task and the law if given. For $\rho\in\{\mu,*\}$ the least cap and mean cost at success $\alpha$ are, respectively,
\[
  m c_\rho+O(\sqrt m),\qquad \alpha m c_\rho+O(\sqrt m).
\]
Also $I_\rho(r)>0$ exactly when $0\le r<c_\rho$.
\end{theorem}

\begin{table}[htbp]
\caption{Limiting queries per copy for the two-bit AND function at $95\%$ success. For $\varepsilon=0.05$, the lower bounds in~\cite[Thm.~1]{suruga} are $c_\mu-\varepsilon c_*$ (rows 1--2) and $(1-\varepsilon)c_*$ (row 3).}
\label{comparison}
\centering
\renewcommand{\arraystretch}{1.13}
\begin{tabular*}{\columnwidth}{@{\extracolsep{\fill}}cllrr@{}}
\toprule
\textbf{Eq. in~\cite{suruga}} & \textbf{Cost} & \textbf{Inputs} & \textbf{Bounds in~\cite{suruga}} & \textbf{Exact}\\
\midrule
(3) & Mean & Uniform & $[1.400,1.425]$ & $\mathbf{1.425}$\\
(5) & Cap & Uniform & $[1.400,1.500]$ & $\mathbf{1.500}$\\
(6) & Cap & Every file & $[1.900,2.000]$ & $\mathbf{2.000}$\\
(4) & Mean & Every file & $1.900$ & $1.900$\\
\bottomrule
\end{tabular*}
\end{table}

For Boolean functions, Blais and Brody~\cite[Thm.~2]{brody} bound the worst-case expected cost at small error. Blanc, Koch, Strassle and Tan~\cite[Thm.~1]{blanc} study mean depth under a given law. These bounds leave constant factors undetermined. Suruga~\cite[Thms.~1--3]{coord} treats coordinatewise error and bounds costs up to constants for small joint error.

Suruga~\cite[Thm.~1]{suruga} writes $\overline D^\mu_0(f)$ and $\overline R_0(f)$ for $c_\mu,c_*$. Like us, Suruga allows randomization for mean cost. For the deterministic cap in~\cite[(5)]{suruga}, fix coins with at least average success under $\mu^m$ and prune paths outside the support. The cap cannot increase. Our limits attain the upper bounds in~\cite[(3), (5), (6)]{suruga}. Suruga proved the last row of Table~\ref{comparison}.

\begin{proof}
Run independent optimal exact algorithms~\cite[Lemmas~5--6]{suruga}. Their total cost has mean $\le mc_\rho$ and variance $\le mq^2$, on every file for $*$. Chebyshev and truncation give the cap. For the mean, solve the whole file exactly with probability $\alpha$ and guess at once otherwise.

For the converse, as $s\downarrow0$,
\begin{equation}
 \log H_\rho(e^{-s})=-sc_\rho+O(s^2).
 \label{small}
\end{equation}
Jensen's inequality for exact algorithms gives the lower bound $-sc_\rho$ for all $s\ge0$. For fixed $\mu$, only trees exact on its support can maximize for small $s$, since there are finitely many trees. Taylor expansion gives the upper bound.

For $*$, minimax gives a law $\nu$ under which every tree exact on $\cX$ costs at least $c_*$ on average. An inexact tree can still be correct on the entire support of $\nu$. Following~\cite[Lemma~4]{suruga}, put $N=|\cX|$ and $\nu_s=(1-Nqs)\nu+Nqs\,\mathrm{Unif}(\cX)$ for $Nqs\le1$. Now every input has probability at least $qs$. Thus a tree wrong anywhere scores at most $1-qs\le e^{-sc_*}$. Exact trees have mean at least $(1-Nqs)c_*$. Hence $e^{-sC}\le1-sC+s^2q^2/2$ gives $H_*\le H_{\nu_s}\le1-sc_*+O(s^2)$. This proves~\eqref{small}, which together with Jensen and~\eqref{dual} gives the claimed sign of $I_\rho$.

Take $s=1/\sqrt m$. Under $\mu^m$ or $\nu_s^m$,~Lemma~\ref{product} now gives
\[
 \alpha\le\exp\{s(t-mc_\rho)+O(ms^2)\}.
\]
Thus $t\ge mc_\rho-O(\sqrt m)$. Without a cap let $p=\Pr(E)\ge\alpha$. Conditioning on success and applying Jensen as in~\cite[proof of Lemma~6, p.~23 of the preprint]{bd} gives
\[
 p\,e^{-s\E[T\mid E]}\le \E[\one_E e^{-sT}]
       \le \exp\{-smc_\rho+O(ms^2)\}.
\]
Hence $\E T\ge p\E[T\mid E]\ge\alpha mc_\rho-O(\sqrt m)$. The worst-case mean is at least this average.
\end{proof}

\subsection{How far do 112 queries go on 64 pairs?}\label{pairs}
Compute the AND of each of 64 pairs. Read one bit per pair, then read the second bit wherever the first was one. With independent fair bits the cost is $64+\mathrm{Bin}(64,1/2)$. At a cap of 112 the algorithm finishes without guessing on more than $99.99\%$ of files. What can we guarantee with 112 queries on an arbitrary file?

\begin{figure}[t]
\centering
\includegraphics[width=\linewidth]{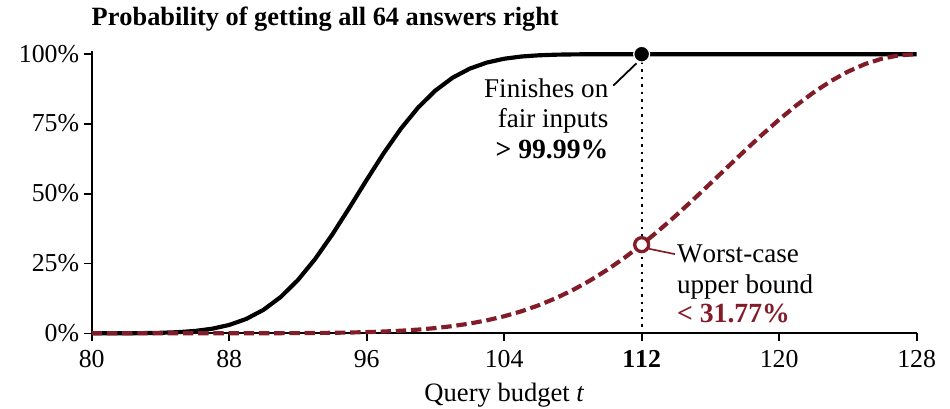}
\caption{AND on 64 pairs. The solid curve shows how often the algorithm finishes on fair inputs without guessing. The dashed curve bounds what any algorithm can guarantee on every file. The gap exceeds 68 percentage points at 112 queries. Lines join integer budgets.}
\label{fig:budget}
\end{figure}

For $2/3\le z\le1$ let $p=z/(2-z)$. Give $11$ probability $p$ and each of $01,10$ probability $(1-p)/2$. A tree can stop at the first zero. If it answers one after $\ell$ consecutive ones, its discounted score is at most
\[
 pz^\ell+\frac{1-p}{2}\sum_{j=1}^\ell z^j=p\qquad(\ell=0,1,2).
\]
If it answers zero on the all-ones path, its total score is at most $1-p\le p$. Lemma~\ref{product} therefore gives the dashed curve in Figure~\ref{fig:budget},
\[
 P_*(64,t)\le z^{-t}\left(\frac{z}{2-z}\right)^{64},
 \qquad z=\max\{2/3,2(t-64)/t\},\quad 80\le t\le128.
\]
For any algorithm limited to 112 queries, there is a file on which its success probability is below $31.77\%$. Even at $t=124$ the bound is $(15/16)^{64}(31/30)^{124}<0.938$.

\newpage

\step{Why 125 queries suffice for a 95\% guarantee}
Read one uniformly random bit from each pair, independently across pairs. Finish up to 61 unresolved pairs in random order and answer one on the rest. We may replace each $00$ by $01$ for the analysis. Restoring a zero can only remove a pair from the unresolved list or leave the list unchanged. With the same order, every other pair still gets its second query if it did before.

Suppose $b$ pairs contain a single zero and the rest are $11$. The first pass finds $S\sim\mathrm{Bin}(b,1/2)$ zeros. For $S<3$, we skip $3-S$ of the $64-S$ unresolved pairs, of which $b-S$ hide zeros. For $S\ge3$ we finish. Since $64-S\ge62$ when $S<3$, a union bound gives
\[
 \Pr(\text{error})\le\frac{\E[(3-S)_+(b-S)]}{62}
 =\frac{b(b^2+b+4)}{124\cdot 2^b}\le\frac{3}{62}<0.05 .
\]
The bound peaks at $b=3,4$ since $h(b+1)-2h(b)=-(b-3)(b^2+b+2)$ for $h(b)=b(b^2+b+4)$. Thus the least cap for $95\%$ success on every file is 125.

\section{Open questions}
When no input forces all $q$ queries, the optimal mean cost $c_*$ is strictly smaller than $q$. What determines the limiting success curve around $mc_*$ in that case? Even for a fixed task, Theorem~\ref{cost} leaves open how the fluctuations of different optimal exact trees interact. For a known budget, can one improve the factor $m^{-1}$ in the worst-case bound~\eqref{sandwich}? Theorem~\ref{loss} leaves this question open. It would also be useful to know whether the same loss for an unknown budget can be forced by a total Boolean function.

\newpage
\section*{AI Disclosure}
The authors used Fable 5.2 and Astra 6.2 to help check the mathematical proofs. They also used AI tools for \LaTeX{} typesetting and data visualization, including Scientific Agent Skills~\cite{skills} for figure design. All mathematical results and conclusions are the authors' own. The authors take full responsibility for the content of the paper.

\end{document}